\documentclass[%
 reprint,
superscriptaddress,
 amsmath,amssymb,
 aps,
 prd,
floatfix
]{revtex4-2}

\usepackage{graphicx}
\usepackage{bm}
\usepackage{hyperref}

\newcommand{\Msun}{M_\odot}
\newcommand{\Mpch}{\mathrm{Mpc}/h}

\begin{document}

\title{Beyond halo mass: An oriented CMB lensing test of how bright galaxies trace the cosmic web with ACT and DESI}

\author{William K. Lee}
 \email{williamlee8@berkeley.edu}
 \affiliation{%
 Department of Physics, University of California, Berkeley, CA 94720, USA
}%
\author{Boryana Hadzhiyska}%
 \email{boryanah@ast.cam.ac.uk}
  \affiliation{%
 Department of Physics, University of California, Berkeley, CA 94720, USA
}%
 \affiliation{%
Institute of Astronomy \& Kavli Institute for Cosmology, Madingley Road, Cambridge, CB3 0HA, UK
}%

\date{\today}

\begin{abstract}
The standard model of the galaxy--halo connection assumes that the galaxy
content of a dark matter halo depends only on its mass. We test this assumption by
stacking the Atacama Cosmology Telescope Data Release 6 cosmic
microwave background lensing map around 5.3 million Dark Energy
Spectroscopic Instrument Bright Galaxy Survey galaxies at $z\approx0.3$,
rotating each cutout so that the local cosmic-web filament, measured from the
surrounding galaxies, lies along a common axis. We extract two profiles from the stack: the monopole, which gives the mean mass profile of the host groups, and the quadrupole, which measures how much of the
surrounding mass lies along the web. We detect the quadrupole at 12--15$\sigma$. We
then predict the quadrupole from a gravity-only \textsc{AbacusSummit} light
cone, fitting the galaxy--halo connection to the monopole and letting the
quadrupole follow with no free parameters. Because the prediction depends on how the galaxies that define the directions
populate halos, which the lensing data do not constrain, we marginalize
over their satellite fraction with a broad prior. We find the measured quadrupole
21\% below the prediction, $A=0.79\pm0.07$ ($3.1\sigma$), at every
stellar mass and radius, and the tension grows to about $4\sigma$ when we fix the
satellite fraction to the value preferred by the small-scale counts
in cells of these galaxies. No halo-mass-only model of the stacked galaxies
closes the gap, even when we fit to both moments at once. 
We interpret the measurement as
evidence that how bright galaxies trace the cosmic web depends on more than
halo mass, and we list the caveats, chief among them the satellite content of
the orienting galaxies, which needs an independent measurement. The oriented quadrupole is a three-point statistic of the
galaxy--galaxy--lensing type, and it will sharpen quickly with upcoming data.
\end{abstract}

\maketitle

\section{Introduction}
\label{sec:intro}

The large-scale distribution of galaxies in the Universe is a powerful
probe of cosmological physics and the growth of cosmic
structure~\cite{Zeldovich1970,Bond1996}. Under the standard cosmological
paradigm, galaxies form and evolve within dark matter halos that trace the cosmic web, the interconnected network of filaments, sheets, and dense nodes generated
by gravitational collapse from primordial fluctuations. While the gravitational
clustering of dark matter is well characterized by cosmological $N$-body
simulations, extracting robust cosmological and astrophysical inferences from
observed galaxy distributions requires modeling the complex, nonlinear
relationship between galaxies and their host dark matter halos. This
galaxy--halo connection is especially intricate in halo outskirts, between one
and several virial radii, where halos continuously accrete matter along
connecting cosmic web filaments. This boundary regime preserves structural
memory of the surrounding web, yet it remains precisely the scale where
theoretical models of structure formation and baryonic physics are subject to
the largest systematic uncertainties~\cite{vanDaalen2011,Chisari2019,AmonEfstathiou2022}.

Within the halo model framework, the statistical relationship between
galaxies and dark matter halos is standardly parameterized through the Halo
Occupation Distribution (HOD; e.g., \cite{Zheng2005,Wechsler2018}), which specifies
the probability distribution of central and satellite galaxies as a function of
host halo mass. Standard formulations of the HOD assume that galaxy occupation is
governed exclusively by halo mass. This mass-only assumption has been central to interpreting galaxy clustering and constructing high-fidelity mock
catalogs to validate cosmological survey pipelines. However, high-resolution
cosmological simulations demonstrate that halo clustering also depends on secondary halo properties, including formation epoch, internal
concentration, and large-scale tidal environment~\cite{Gao2005,Wechsler2006,Hadzhiyska2020,Xu2021}, and that galaxy occupation may as well, an effect known as galaxy assembly bias. Disentangling assembly bias from halo
mass has proven difficult with conventional clustering measurements:
standard observables, such as the two-point correlation function, galaxy--galaxy
lensing, and stacked Sunyaev--Zel'dovich (SZ) profiles, average azimuthally over the
angular direction around each halo, discarding directional structure and suffering
from severe parameter degeneracies~\cite{Zentner2014}. Consequently, observational
evidence for galaxy assembly bias remains actively debated~\cite{Miyatake2016,Zu2017,MonteroDorta2017,Niemiec2018,Yuan2021,Yuan2024,Liu2026}.

Oriented stacking provides a direct empirical method to recover this
directional information. Rather than averaging map cutouts azimuthally, the
oriented stacking technique determines a local large-scale structure axis for each system, such as the orientation of an adjacent cosmic filament, and rotates individual map cutouts to align this axis before stacking. Lokken et al.\
introduced this technique for the thermal SZ effect using data from the
Atacama Cosmology Telescope (ACT) and the Dark Energy Survey~\cite{Lokken2022,Lokken2025},
which was subsequently investigated in hydrodynamical simulations~\cite{Lokken2023}
and applied to the kinematic SZ (kSZ) effect around Dark Energy Spectroscopic
Instrument (DESI) galaxies, providing the first detection of how the gas around galaxy groups aligns with the cosmic web~\cite{Hadzhiyska2024filaments}. Related approaches
have stacked signals along galaxy pairs or filament
spines~\cite{Tanimura2019,deGraaff2019,Tanimura2020,Li2025filaments}, while
Ref.~\cite{Toscano2023} stacked \textit{Planck} lensing maps around rich clusters
oriented along their member galaxies.

Cosmic Microwave Background (CMB) lensing provides a particularly powerful
and clean map for oriented stacking. The lensing convergence $\kappa$ directly
measures the integrated projected matter density, including both dark matter and baryons, from a single, precisely known source screen at $z \approx 1100$. Unlike
galaxy--galaxy lensing, CMB lensing is free from shape noise and intrinsic alignments~\cite{Mandelbaum2018}, an advantage when measuring subtle alignment signals on group and filament scales.
The ACT Data Release 6 (DR6) CMB lensing maps~\cite{Madhavacheril2024,Qu2024,MacCrann2024}
cover over $9{,}400\,\mathrm{deg}^2$ (roughly a quarter of the sky) at a depth and
angular resolution capable of detecting individual galaxy groups in
cross-correlation~\cite{Farren2024}. Furthermore, isotropic stacks of this map
around DESI galaxies have already been used to weigh their halos~\cite{Hadzhiyska2025fgas}.

In this paper, we measure the oriented stack of the ACT DR6 CMB lensing
convergence around DESI Bright Galaxy Survey (BGS) galaxies across four cumulative
stellar-mass thresholds, decomposing the stacked signal into a monopole (the
standard isotropic profile) and a quadrupole (the anisotropic component aligned with
the local filament axis). The oriented quadrupole represents a three-point
statistic: it correlates the CMB convergence field with the positions of the stacked
galaxies and the filament orientations inferred from the surrounding galaxy
distribution, and can be formalized as a projection of the
galaxy--galaxy--convergence bispectrum~\cite{Harscouet2026}. While this bispectrum
has recently been detected on large, quasi-linear
scales~\cite{Farren2023,Harscouet2025bispectrum}, and its galaxy--shear analog has
been probed on small scales via galaxy--galaxy--galaxy lensing~\cite{Simon2013},
here we exploit this three-point information on nonlinear scales of
$1\text{--}2\,\Mpch$ around individual galaxy groups to directly test the
galaxy--halo connection.

To interpret this measurement, we construct an exact forward model of the
oriented stack using mock light cones from the \textsc{AbacusSummit} cosmological
simulation suite~\cite{Maksimova2021,Hadzhiyska2021lc}. We calibrate a standard
halo-mass-only HOD against the measured monopole profile, allowing us to predict the
corresponding quadrupole moment with zero free parameters. Because the predicted
quadrupole depends sensitively on the spatial density and halo occupation of the
orienting galaxies, we match the orienting tracer population between the simulation
and the observational data and marginalize over the orienting satellite fraction. We
find that the measured quadrupole amplitude is $21\%$ below the model prediction,
$A=0.79\pm0.07$ ($3.1\sigma$), consistently across all stellar-mass thresholds and
radial bins. This tension increases to approximately $4\sigma$ when the satellite
fraction is fixed to values inferred from small-scale counts-in-cells measurements.
We demonstrate that no variation within a halo-mass-only HOD for the stacked
galaxies can reconcile this deficit, confirm its robustness against null tests and
alternative lensing reconstructions, and examine potential physical mechanisms and
observational caveats inherent to photometric selections and gravity-only
simulations.

The paper is structured as follows. Section~\ref{sec:data} describes the
observational data, Sec.~\ref{sec:methods} details the oriented stacking
methodology and profile extraction, Sec.~\ref{sec:model} outlines the
forward-modeling pipeline on \textsc{AbacusSummit}, Sec.~\ref{sec:results} presents
our empirical measurements and model fits, and Sec.~\ref{sec:discussion} discusses
physical interpretations and systematic caveats. We conclude in
Sec.~\ref{sec:conclusions}. Throughout this work, we assume the fiducial
\textsc{AbacusSummit} (\textit{Planck} 2018) cosmology and express comoving
distances in $\Mpch$.

\section{Data}
\label{sec:data}

\subsection{The DESI Bright Galaxy Survey}
\label{sec:bgs}

The Dark Energy Spectroscopic Instrument (DESI) is a multi-object spectrograph
on the Mayall telescope at Kitt Peak that is measuring redshifts for tens of
millions of galaxies over a third of the
sky~\cite{Levi2013,DESI2016a,DESI2022instrument,Silber2023,Miller2023}. We do
not use the spectroscopy here. Our sample is the photometric Bright Galaxy
Survey~\cite{Hahn2023}, selected from Data Release 9 of the DESI Legacy
Imaging Surveys, with the photometric redshifts of Ref.~\cite{Zhou2023xcorr},
which are calibrated on DESI spectra and have errors
$\sigma_z/(1+z)\lesssim0.02$, and with stellar masses from a machine-learning
estimate trained on the Baryon Oscillation Spectroscopic Survey (BOSS) Constant Mass (CMASS) sample~\cite{Zhou2021,Zhou2023LRG}.

Following Ref.~\cite{Hadzhiyska2024filaments}, we keep galaxies with
$\log(M_*/\Msun)>10.5$, which live in halos above about $10^{12}\,\Msun$ and
give the strongest lensing signal, and photometric redshifts $0.09<z<0.55$.
Inside the ACT lensing mask this leaves 5.26 million galaxies with a median
redshift of $0.29$, at which one arcminute is $0.24\,\Mpch$. We also use three
higher thresholds (Table~\ref{tab:populations}). Each population is a subset of the previous
one, so the four measurements are strongly correlated and are never treated as
independent.

\paragraph{The orienting sample}
We do not measure the filament directions from the
stacked galaxies but from the full photometric BGS catalog with
$\sigma_z<0.05$, which contains 1{,}208 galaxies per deg$^2$, following the kSZ measurement of
Ref.~\cite{Hadzhiyska2024filaments}. The stacked samples consist of its more massive
members, more than half of it for the lowest threshold. The density of the orienting sample sets how well we can
measure the directions and its composition sets which structures they
point at; both matter for the prediction (Sec.~\ref{sec:matching}).

\subsection{The ACT DR6 lensing map}
\label{sec:act}

The lensing convergence measures the matter overdensity integrated along the line of
sight, weighted by the lensing kernel,
\begin{align}
  \kappa(\hat{\bm n}) &= \int_0^{\chi_*}\! d\chi\, W_\kappa(\chi)\,
  \delta_\mathrm{m}(\chi\hat{\bm n};z),\nonumber\\
  W_\kappa(\chi) &= \frac{3H_0^2\Omega_\mathrm{m}}{2c^2}\frac{\chi}{a(\chi)}
  \Big(1-\frac{\chi}{\chi_*}\Big),
  \label{eq:kappa}
\end{align}
where $\chi_*$ is the comoving distance to the last-scattering surface. We use
the ACT DR6 convergence map~\cite{Madhavacheril2024,Qu2024}, reconstructed
from observations taken between 2017 and 2021 at 90 and 150\,GHz with a
profile-hardened quadratic estimator that suppresses the thermal SZ and
dusty-galaxy foregrounds~\cite{Sailer2020,MacCrann2024}. Our baseline is the
temperature-only reconstruction. We use the minimum-variance (temperature plus
polarization), polarization-only and cosmic infrared background (CIB)-deprojected reconstructions, along with 200
reconstructions of simulated skies processed through the same
pipeline~\cite{Farren2024}, as systematic tests (Sec.~\ref{sec:nulls}). We keep
only multipoles $L\leq3000$, removing noisy small-scale modes and smoothing
the map on scales below about 4 arcmin, and apply the same cut to the
simulated maps. We retain galaxies where the wide ACT DR6 mask (the 70\%
Galactic cut on the extended footprint, apodized over $1.5^\circ$) with point
sources removed equals unity, and where the DR6 lensing analysis mask averages
at least 0.95 over the cutout, excluding the apodized boundaries.
We do not mask clusters.

\section{Measurement}
\label{sec:methods}

This section describes the three steps of our measurement. We first find the
filament direction at each galaxy, then stack and decompose the map, and
finally estimate errors and significances.

\subsection{Filament directions}
\label{sec:directions}

We follow the projected tidal-tensor method of Ref.~\cite{Alonso2016}. We
count the orienting galaxies on a \textsc{HEALPix} map~\cite{Gorski2005} with
$N_\mathrm{side}=2048$ (pixels of 1.7 arcmin), convert to an overdensity
$\delta_g$, and smooth with a Gaussian of standard deviation 1.8 arcmin to suppress shot
noise.
We solve the Poisson equation $\nabla^2\phi=\delta_g$ on the sphere by
dividing the harmonic coefficients by $-\ell(\ell+1)$, obtaining a
potential whose second derivatives give the
two-dimensional tidal tensor $t_{ab}=\partial_a\partial_b\phi$. At the
position of each stacked galaxy we diagonalize this tensor. The eigenvector
with the smaller eigenvalue points along the direction in which the matter is
least compressed---the local filament axis. We call its angle on the
sky $\psi$.

Three properties of these directions matter for what follows. First, a galaxy
does not bias its own direction. A point source at the center of the smoothing
kernel adds a multiple of the identity matrix to the tensor at its own
position, which shifts both eigenvalues equally and leaves the eigenvectors
unchanged. Second, the shot noise of neighboring galaxies and the projection
of a three-dimensional web onto the sky both scatter $\psi$ about the true
direction. Neither biases the stack, but both dilute it, by an amount that
depends on the density and the redshift distribution of the orienting sample.
Third, the directions depend on which galaxies define $\delta_g$. In the mocks,
halving the density of the orienting sample or removing its satellite galaxies
lowers the quadrupole by tens of percent (Sec.~\ref{sec:orienting}).
A model prediction is therefore only meaningful if the mock is oriented by a
sample like the one that orients the data (Sec.~\ref{sec:matching}).

\subsection{The oriented stack}
\label{sec:stack}

For each stacked galaxy we cut out a 22-arcmin square of the convergence map
with 0.5-arcmin pixels, using the tangent-plane projection of
\texttt{pixell}~\cite{pixell} as in Ref.~\cite{Hadzhiyska2025fgas}, rotate it
by $\psi$ so that the filament axis is vertical, and average over the sample.
From the stacked image we extract two profiles in six radial bins of 1.5
arcmin out to 9 arcmin, or $2.1\,\Mpch$ at the median redshift. The monopole is
the mean convergence in each annulus,
\begin{equation}
  \bar\kappa(\theta)=\big\langle\kappa\big\rangle_\mathrm{annulus},
  \label{eq:m0}
\end{equation}
and the quadrupole weights each pixel by the cosine of twice its angle $\varphi$
from the filament axis,
\begin{equation}
  \kappa_{m=2}(\theta)=2\big\langle\kappa\cos2\varphi\big\rangle_\mathrm{annulus}.
  \label{eq:m2}
\end{equation}
The monopole is the usual isotropic lensing profile. The quadrupole measures the anisotropy of the convergence about the filament axis,
and it is positive if more mass lies along the web than across it. A filament
axis has no sense, since $\psi$ and $\psi+\pi$ describe the same axis, so all
odd moments of the stack vanish, and the quadrupole of the cutouts rotated by
a further $45^\circ$ must vanish too. We use the latter as a null test
(Sec.~\ref{sec:nulls}).

\begin{figure*}
\centering
\includegraphics[width=\textwidth]{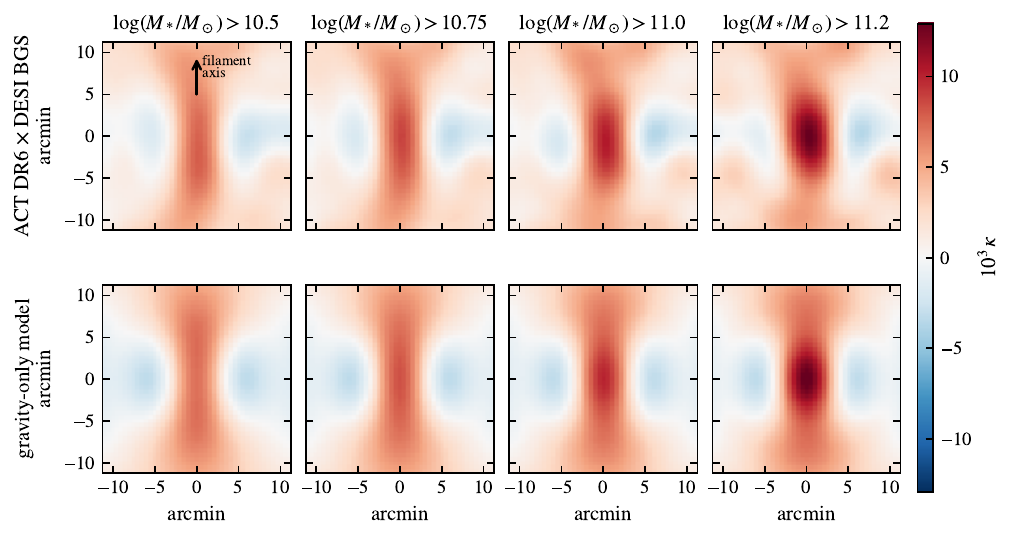}
\caption{Oriented stacks of the CMB lensing convergence. Top: the ACT DR6 map
stacked around the four BGS populations, with every cutout rotated so that the
local filament, measured from the surrounding galaxies, runs vertically.
Bottom: the same stack of the gravity-only \textsc{AbacusSummit} model with the
HOD fitted to the monopole of each population. The images are
$22\times22$ arcmin ($5.2\,\Mpch$ on a side at the median redshift). Both the
data and the model are smooth because the maps keep only multipoles
$L\leq3000$, so features smaller than about 4 arcmin are removed; the model
image has no instrument noise. The simulations and observed data
produce visually similar oriented stacks; the quantitative difference between the
data and the model is isolated through the multipole profile decomposition
(Fig.~\ref{fig:profiles}).}
\label{fig:stacks}
\end{figure*}

Both profiles are linear in $\kappa$, so we can write each annulus as a
filter of the map evaluated at the galaxy position. The monopole is a spin-0
filter of $\kappa$ and the quadrupole is a spin-2 filter, combined with
$\cos2\psi$ and $\sin2\psi$ at each object. We evaluate these filters with
nonuniform spherical-harmonic synthesis, applying the same $L\leq3000$ cut, and
use this harmonic form for both the data and the model. It reproduces the
cutout estimator galaxy by galaxy up to the pixelization and interpolation of
the cutouts, which change individual bins by up to 25\%, and it lets
us stack the $4\times10^8$ halos and particles of the model
(Sec.~\ref{sec:exact}). Figure~\ref{fig:stacks} shows the stacked images of
the data and of the best-fitting model.

\subsection{Errors and significances}
\label{sec:stats}

We estimate the covariance of the profiles with a delete-one jackknife over
the 707 \textsc{HEALPix} regions of about 13\,deg$^2$ ($N_\mathrm{side}=16$) that
contain stacked galaxies. We compute the jackknife jointly for both moments
and for all four populations, so that correlations between bins, between
moments and between the nested populations are all included. We use a jackknife
because neighboring cutouts overlap and share the same large-scale
modes. The scatter of individual cutouts underestimates the jackknife variance
up to fivefold for the quadrupole and more than twentyfold for the monopole
at large radii.

The $L\leq3000$ cut correlates adjacent radial bins strongly. Three eigenmodes
of the covariance carry more than 99.7\% of the variance of each profile, and
the remaining modes are noisy and poorly measured, so we keep only the three
leading modes. With $\mathbf U$ the $6\times3$ matrix of the three leading
eigenvectors of the jackknife covariance $\mathbf C$, we reduce a six-bin profile
$\bm x$ to the three numbers $\tilde{\bm x}=\mathbf U^\top\bm x$,
and compare a data vector $\bm d$ with a model $\bm m$ through
\begin{align}
  \chi^2 &= (\tilde{\bm d}-\tilde{\bm m})^\top\tilde{\mathbf C}^{-1}
            (\tilde{\bm d}-\tilde{\bm m}), \nonumber\\
  \tilde{\mathbf C} &= \mathbf U^\top\big(\mathbf C/h+\mathbf C_\mathrm{m}\big)\mathbf U.
  \label{eq:chi2}
\end{align}
Here $h$ is the Hartlap factor for the finite number of jackknife
regions~\cite{Hartlap2007}, which is within 1\% of unity, and
$\mathbf C_\mathrm{m}$ is the model's own sample variance, which we estimate by a
jackknife over the simulated footprint (Sec.~\ref{sec:sim}). We validated the
jackknife errors in two ways. On an ensemble of stacks with random
orientations, which are pure noise by construction, the jackknife yields the
expected $\chi^2$ distribution, and the scatter of the real stack across
simulated reconstructions of the ACT map matches the jackknife error of both
moments (Sec.~\ref{sec:nulls}).

We summarize every comparison with a single number, the amplitude $A$ of the
data relative to a model template, which we fit by generalized least squares,
\begin{equation}
  A=\frac{\tilde{\bm m}^\top\tilde{\mathbf C}^{-1}\tilde{\bm d}}
         {\tilde{\bm m}^\top\tilde{\mathbf C}^{-1}\tilde{\bm m}},
  \qquad
  \sigma_A=\big(\tilde{\bm m}^\top\tilde{\mathbf C}^{-1}\tilde{\bm m}\big)^{-1/2},
  \label{eq:amp}
\end{equation}
which gives the minimum-variance measure of the strength of a signal of known
shape. Here $A=1$ means agreement with the model, $A/\sigma_A$ gives the
detection significance, and $(A-1)/\sigma_A$ gives the tension with the model,
both in units of standard deviations of a one-parameter fit. The four
populations are nested and their amplitudes are strongly correlated, so we obtain joint
values by a least-squares fit of one common amplitude to the four, using the
jackknife covariance of the four amplitudes, rather than averaging.

\section{The model}
\label{sec:model}

Our model answers one question: what quadrupole does gravity alone predict for
galaxies placed in halos by halo mass only, once we have reproduced the monopole? This section describes the simulation, the galaxy--halo
connection, the exact evaluation of the stack, how we match the mock to the
data, and the monopole fit.

\subsection{Simulation and convergence map}
\label{sec:sim}

We use the \textsc{AbacusSummit} base-resolution box \texttt{c000\_ph000},
with $6912^3$ particles of mass $2.1\times10^9\,\Msun/h$ in a $2\,\mathrm{Gpc}/h$
volume at the \textit{Planck} 2018
cosmology~\cite{Maksimova2021,Garrison2021}, and its halo light
cone~\cite{Hadzhiyska2021lc}, which covers one octant of the sky from $z=0.1$
and contains \textsc{CompaSO} halos~\cite{Hadzhiyska2022compaso} down to 35
particles, or $10^{10.9}\,\Msun/h$. The resolution matters because the
orienting sample needs halos down to about $10^{11.3}\,\Msun/h$. The larger but coarser ``huge'' box gives predicted quadrupoles that agree to 0.5\% where the two overlap.

We build the convergence map by summing the particle shells of the light cone
in the Born approximation, weighting each by the kernel of Eq.~\eqref{eq:kappa}
following Ref.~\cite{Hadzhiyska2023synthetic}, out to $z=0.81$, the largest
redshift at which the octant is complete. Matter beyond this distance is
uncorrelated with the stacked galaxies, so omitting it changes the noise of
the mock map but not the mean stack. Hadzhiyska et al.~\cite{Hadzhiyska2025fgas} showed that the quadratic-estimator reconstruction of
the ACT map returns unbiased convergence profiles on these scales
with an end-to-end simulation, so we apply only the
$L\leq3000$ cut to the mock map. The mock contains no baryons; we return to
this point in Sec.~\ref{sec:discussion}. We keep stacked objects more than
$1^\circ$ from the edges of the octant (4{,}891\,deg$^2$), and estimate the model's
sample variance from a jackknife over 104 regions of the mock
footprint.

\subsection{Galaxy--halo connection}
\label{sec:hod}

We populate the halos with the standard five-parameter, halo-mass-only HOD of
Ref.~\cite{Zheng2005} as implemented in \textsc{AbacusHOD}~\cite{Yuan2022},
adapted to the light cone~\cite{Hadzhiyska2021lc}. The mean numbers of
central and satellite galaxies in a halo of mass $M$ are
\begin{align}
  \langle N_\mathrm{cen}\rangle &= \tfrac12\Big[1+\operatorname{erf}\Big(\frac{\log M-\log M_\mathrm{cut}}{\sqrt2\,\sigma}\Big)\Big],\label{eq:hod_cen}\\
  \langle N_\mathrm{sat}\rangle &= \langle N_\mathrm{cen}\rangle
  \Big(\frac{M-\kappa_\mathrm{cut} M_\mathrm{cut}}{M_1}\Big)^{\alpha},
  \label{eq:hod}
\end{align}
where $M_\mathrm{cut}$ is the halo mass at which half of the halos host a
central, $\sigma$ the width of that transition, $M_1$ the mass at which a halo
hosts one satellite on average, $\alpha$ the slope of the satellite number
with mass and $\kappa_\mathrm{cut} M_\mathrm{cut}$ the minimum mass for satellites. We place satellites
on randomly chosen halo particles, so they follow the dark matter.
By construction the galaxy content of a halo depends on its mass only; this is
the assumption we test.

\subsection{The expected stack of any HOD}
\label{sec:exact}

Because the stack is linear in the galaxy weights, the expected stack of any HOD is
a weighted sum over the halos of the light cone, and we can tabulate the sum
once. We evaluate the harmonic filters of Sec.~\ref{sec:stack} at every halo
center and at up to 32 particles per halo, $4\times10^8$ objects in total,
combine the quadrupole filter with the filament direction at each object, and
sum the values in bins of halo mass (0.01\,dex), redshift ($\Delta z=0.02$) and
jackknife region, separately for centrals and for satellites. For HOD
parameters $\bm\vartheta$ we compute the expected profile, matched to the redshift
distribution $p(z)$ of the stacked galaxies, as
\begin{equation}
  \langle\kappa\rangle(\bm\vartheta)=\sum_z p(z)\,
  \frac{\sum_M\big[N_\mathrm{cen}S_\mathrm{cen}+N_\mathrm{sat}S_\mathrm{sat}\big]}
       {\sum_M\big[N_\mathrm{cen}n_\mathrm{cen}+N_\mathrm{sat}n_\mathrm{sat}\big]},
  \label{eq:exact}
\end{equation}
where $S(M,z)$ are the tabulated sums of the filter values, $n(M,z)$ the halo
counts and $N_\mathrm{cen}$, $N_\mathrm{sat}$ the occupations of
Eqs.~\eqref{eq:hod_cen} and~\eqref{eq:hod}. We evaluate Eq.~\eqref{eq:exact} in milliseconds,
eliminating the need for an emulator and letting us explore the HOD freedom
exhaustively (Sec.~\ref{sec:importance}). We verified the tabulation against
mocks populated galaxy by galaxy on the same light cone with the best-fit
HODs, downsampled to the data's redshift distribution and oriented by the
same field: their stacked monopoles and quadrupoles agree with
Eq.~\eqref{eq:exact} to 0.2\%, far below the measurement error. Deleting one region at a time gives
the model's sample variance.

\subsection{Matching the mock to the data}
\label{sec:matching}

To ensure a faithful forward model, we match three key components of
the simulation to the observations: the stacked galaxy sample, the survey
footprint, and the orienting galaxy sample.

\paragraph{The stacked sample}
Weighting each redshift slice by $p(z)$ in
Eq.~\eqref{eq:exact} matches the simulated stack to the observed photometric
redshift distribution of each stellar-mass population. Treating the photometric
$p(z)$ as the true redshift distribution is conservative: photometric redshift
errors broaden $p(z)$ relative to the true underlying redshift distribution, so
the mock galaxies are spread over a slightly wider line-of-sight range and are,
if anything, slightly more diluted by projection than the real data (which would
lower the predicted quadrupole rather than exaggerate the observed deficit). In
addition, any HOD we consider must predict an angular number density at
least as large as the observed sample so that random downsampling can match the
observed density; the best-fit HODs satisfy this condition, and we enforce it on
every candidate model in the exploration of Sec.~\ref{sec:importance}.

\paragraph{The footprint}
We apply the same footprint masking and edge
exclusions to the mock catalog as to the data (Secs.~\ref{sec:act}
and~\ref{sec:sim}), ensuring that the simulated galaxy overdensity field
experiences the same boundary effects when reconstructing the tidal tensor and
local filament directions.

\paragraph{The orienting sample}
To orient the mock stacks, we construct a
data-like orienting catalog on the light cone using a standard halo-mass-only
HOD whose threshold $M_\mathrm{cut}(z)$ is tuned in narrow redshift bins to
reproduce both the angular number density and the redshift distribution of the
real orienting galaxies. We then compute the mock overdensity map and filament
directions using the same \textsc{HEALPix} resolution, Gaussian smoothing scale,
and edge treatment as for the data.

Because satellite galaxies preferentially reside in massive groups and clusters,
the satellite fraction $f_\mathrm{sat}$ of the orienting sample controls how
strongly the reconstructed tidal field aligns toward massive halos; as a
result, the predicted quadrupole depends steeply on $f_{\mathrm{sat}}$
(Sec.~\ref{sec:deficit}). HOD fits to the Sloan Digital Sky Survey (SDSS) main sample and the
spectroscopic DESI BGS yield satellite fractions in the range $10\text{--}30\%$
depending on the luminosity threshold~\cite{Zehavi2011,Prada2025}. For our
headline result we therefore marginalize over a uniform prior
$f_\mathrm{sat} \in [0.10, 0.30]$, while using a fiducial orienting sample near the
midpoint ($f_\mathrm{sat} = 19\%$) for visualization in Figs.~\ref{fig:stacks}
and~\ref{fig:profiles}. To reduce our reliance on this prior, we also constrain the orienting satellite fraction from the small-scale counts-in-cells
clustering of the data in Sec.~\ref{sec:orienting}. Finally, because the
\textsc{AbacusSummit} light cone begins at $z=0.1$ whereas a few percent of the
real orienting galaxies lie at $z<0.1$, we restrict the observational orienting
sample to $z\geq0.1$ in our baseline analysis to match the simulation volume;
including all $z<0.1$ orienting galaxies shifts the inferred quadrupole
amplitude by much less than its statistical uncertainty
(Table~\ref{tab:amplitudes}).

\subsection{Fitting the monopole}
\label{sec:likelihood}

We fit the HOD parameters to the monopole with the Gaussian likelihood
$\ln\mathcal L=-\chi^2/2$ of Eq.~\eqref{eq:chi2}, uniform priors
(Table~\ref{tab:populations}) and the nested sampler
\texttt{dynesty}~\cite{Speagle2020}. We fit five parameters to three
numbers, so the individual parameters are degenerate while the mean host mass
and the monopole itself are well determined. For the same reason the fit has
no degrees of freedom left, and we cannot turn its $\chi^2$ into a
probability; a value of order unity means that we reproduce each of the three modes
within its error. The best-fit HOD gives our quadrupole prediction;
propagating the full posterior changes the amplitudes by a fifth of their
error at most. We never include the quadrupole in the fit.

\section{Results}
\label{sec:results}

\begin{table*}
\caption{The four stacked populations. $N_\mathrm{gal}$ is the number of
galaxies inside the ACT mask, the next two columns give the detection
significance $A/\sigma_A$ of the monopole and of the quadrupole, and the rest
give the best-fit HOD of the monopole (masses in $\Msun/h$), its $\chi^2$ for
three modes, the satellite fraction and the mean host halo mass. The last row
gives the uniform priors of the fit.}
\label{tab:populations}
\begin{ruledtabular}
\begin{tabular}{lccccccccccc}
$\log(M_*/\Msun)>$ & $N_\mathrm{gal}$ & monopole & quadrupole & $\log M_\mathrm{cut}$ & $\log M_1$ & $\sigma$ & $\alpha$ & $\kappa_\mathrm{cut}$ & $\chi^2$ & $f_\mathrm{sat}$ & $\log\bar M_\mathrm{h}$ \\
\hline
10.5  & 5{,}256{,}262 & $14.8\sigma$ & $15.0\sigma$ & 12.09 & 14.20 & 0.13 & 0.73 & 0.52 & 1.2 & 0.06 & 12.87 \\
10.75 & 3{,}823{,}467 & $15.6\sigma$ & $15.0\sigma$ & 12.17 & 14.15 & 0.05 & 0.43 & 1.07 & 1.7 & 0.14 & 12.94 \\
11.0  & 2{,}201{,}667 & $16.2\sigma$ & $14.5\sigma$ & 12.35 & 14.17 & 0.03 & 0.63 & 0.91 & 0.8 & 0.10 & 13.07 \\
11.2  & 1{,}067{,}528 & $17.0\sigma$ & $11.9\sigma$ & 12.61 & 14.19 & 0.14 & 0.65 & 1.32 & 0.3 & 0.10 & 13.25 \\
\hline
prior & & & & 11.0--13.3 & 12.8--14.2 & 0.01--1 & 0.35--1.85 & 0.01--2.5 & & & \\
\end{tabular}
\end{ruledtabular}
\end{table*}

\subsection{Detections and monopole fits}
\label{sec:detection}

\begin{figure*}
\centering
\includegraphics[width=\textwidth]{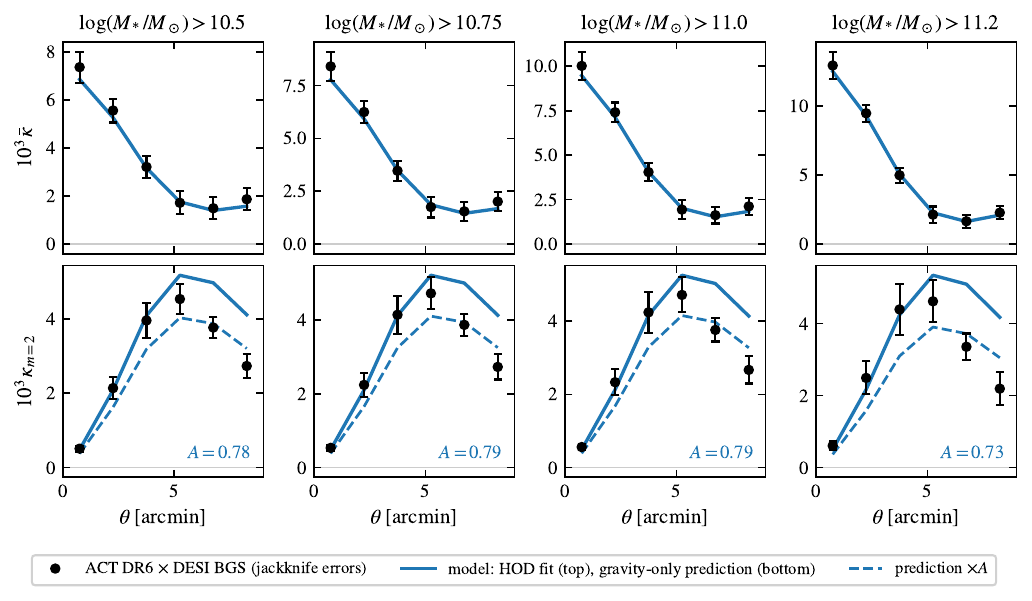}
\caption{Monopole (top) and quadrupole (bottom) of the ACT DR6 convergence
around the four BGS populations. Points are the data with jackknife errors;
adjacent bins are strongly correlated by the $L\leq3000$ cut. Solid lines are
the model: the HOD fit for the monopole, and the parameter-free gravity-only
prediction for the quadrupole. Dashed lines are the quadrupole prediction
rescaled by the best-fit amplitude $A$.}
\label{fig:profiles}
\end{figure*}

Figure~\ref{fig:stacks} shows the stacked images and Fig.~\ref{fig:profiles}
the profiles. We detect both moments at more than ten standard deviations
in every population (Table~\ref{tab:populations}), and the simulations and observed
data produce visually similar oriented stacks (Fig.~\ref{fig:stacks}).

The HOD reproduces the monopole of every population, and the implied mean host
mass rises with the stellar-mass threshold (Table~\ref{tab:populations}). The
individual parameters and the satellite fraction of the stacked galaxies remain
poorly constrained, as expected for five parameters and three numbers. We show
in Sec.~\ref{sec:importance} that this freedom hardly affects the quadrupole.

\subsection{The quadrupole deficit}
\label{sec:deficit}

\begin{figure*}
\centering
\includegraphics[width=\textwidth]{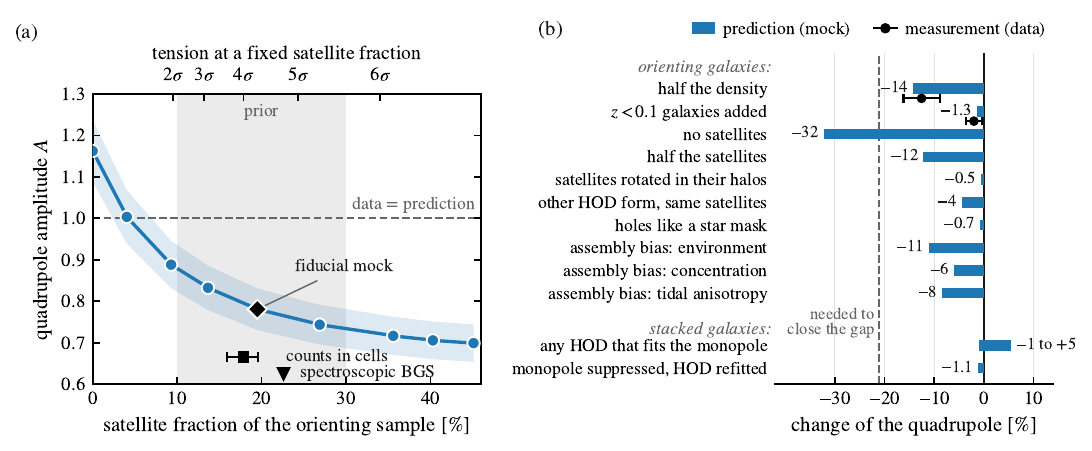}
\caption{(a) Joint quadrupole amplitude against the satellite fraction of the
mock orienting sample. Blue circles are the nine mock samples, the black diamond
marks the fiducial mock, and the band is the $1\sigma$ error of the measurement,
common to all of them. The shaded range is
the prior of the headline result; the top axis gives the tension with $A=1$ at
a fixed satellite fraction. The square marks the satellite fraction preferred by the counts in cells of the real orienting galaxies, with a bar showing the spread over cell sizes rather than a statistical uncertainty, and the triangle the value from spectroscopic HOD fits to the full BGS~\cite{Prada2025}. Note that only their horizontal positions are meaningful. (b) Change of the predicted quadrupole of the lowest
threshold under changes of the mock orienting sample or of the HOD of the
stacked galaxies (bars). The black points show the change in the measured quadrupole when the same modification is applied to the real orienting galaxies, which we did for halving their density and for adding those at $z<0.1$ (unclustered points in the mock, since the light cone starts at $z=0.1$). Their error bars are jackknife errors on the ratio of the modified to the baseline amplitude, which are small because both stacks use the same galaxies and the same lensing map. The dashed line is the change that would remove the
deficit. The fiducial mock orienting sample is a standard halo-mass-only HOD with $\sigma=0.3$,
$M_1=10^{1.2}M_\mathrm{cut}$, $\alpha=1$ and $\kappa_\mathrm{cut}=1$.}
\label{fig:satfrac}
\end{figure*}

The measured quadrupole falls short of our prediction in every population
(Fig.~\ref{fig:profiles}). With the fiducial orienting sample, each of the four
amplitudes lies about four standard deviations below unity
(Table~\ref{tab:amplitudes}). Because the predicted quadrupole---and thus
the inferred amplitude---depends on the satellite fraction $f_\mathrm{sat}$ of the
orienting sample (Fig.~\ref{fig:satfrac}a), we marginalize over $f_\mathrm{sat}$ by
repeating the model prediction across nine mock orienting catalogs spanning a
range of $f_\mathrm{sat}$ values, interpolating the conditional best-fit amplitude
$\hat{A}(f_\mathrm{sat})$ and its uncertainty $\sigma_A(f_\mathrm{sat})$, and
integrating the conditional Gaussian posterior against the uniform prior
$\pi(f_\mathrm{sat})$ of Sec.~\ref{sec:matching}:
\begin{equation}
  p(A \mid \bm{d}) = \int\!df_\mathrm{sat}\,
  p(A \mid f_\mathrm{sat}, \bm{d})\,\pi(f_\mathrm{sat}),
  \label{eq:marg}
\end{equation}
where $p(A \mid f_\mathrm{sat}, \bm{d}) =
\mathcal{N}\big(A \mid \hat{A}(f_\mathrm{sat}),\,\sigma_A^2(f_\mathrm{sat})\big)$
denotes a normal distribution in $A$ with mean $\hat{A}(f_\mathrm{sat})$ and
variance $\sigma_A^2(f_\mathrm{sat})$.
For the four correlated populations combined, the mean and the standard
deviation of this marginalized posterior are
\begin{equation}
  A=0.79\pm0.07\quad(3.1\sigma),
\end{equation}
where the quoted tension corresponds to the tail probability
$P(A\geq 1 \mid \bm{d})$ under $p(A \mid \bm{d})$, expressed in equivalent
Gaussian standard deviations. If we fix the satellite fraction
instead of marginalizing it, the tension grows for every value that
the measurements of Sec.~\ref{sec:orienting} support (Fig.~\ref{fig:satfrac}a,
Table~\ref{tab:amplitudes}). The deficit does not depend on stellar mass or on
radius: the lowest and the highest thresholds agree at the $1.7\sigma$ level, and the inner three and the outer three bins agree within their errors when we fit them separately
(Table~\ref{tab:nulls}). The quadrupole is lower than predicted by one factor,
across the transition from the one-halo to the two-halo regime.

\begin{table*}
\caption{Quadrupole amplitude $A$ (data divided by the gravity-only
prediction). Top: three treatments of the satellite fraction of the mock
orienting sample; the last two columns combine the four correlated populations
and give the tension with $A=1$. Errors include the jackknife and the model's
sample variance, plus the width of the prior in the marginalized row and the
spread over cell sizes in the counts-in-cells row. Bottom: the freedom of the
HOD of the stacked galaxies, with the fiducial orienting sample
(Sec.~\ref{sec:importance}). The data are oriented by their $z\geq0.1$
galaxies, as the mock is; using all of them lowers the amplitudes by $0.015$.
The $\chi^2$ of the four fiducial amplitudes against $A=1$ is 25.7 for four
degrees of freedom.}
\label{tab:amplitudes}
\begin{ruledtabular}
\begin{tabular}{lcccccc}
 & $>10.5$ & $>10.75$ & $>11.0$ & $>11.2$ & joint & tension \\
\hline
\multicolumn{7}{l}{\emph{Satellite fraction of the mock orienting sample}} \\
fiducial sample, 19\% & $0.78\pm0.05$ & $0.79\pm0.05$ & $0.79\pm0.05$ & $0.73\pm0.06$ & $0.78\pm0.05$ & $4.4\sigma$ \\
marginalized, uniform 10--30\% (headline) & $0.79\pm0.07$ & $0.79\pm0.07$ & $0.80\pm0.07$ & $0.73\pm0.07$ & $0.79\pm0.07$ & $3.1\sigma$ \\
fixed by counts in cells, 18\% (Sec.~\ref{sec:orienting}) & $0.79\pm0.05$ & $0.80\pm0.05$ & $0.80\pm0.06$ & $0.74\pm0.06$ & $0.79\pm0.05$ & $3.9\sigma$ \\
\hline
\multicolumn{7}{l}{\emph{HOD of the stacked galaxies}} \\
largest $A$ among the HODs that fit the monopole & $0.79$ & $0.80$ & $0.80$ & $0.74$ & & \\
$A$ against the HOD that best fits both moments & $0.85$ & $0.84$ & $0.82$ & $0.75$ & & \\
that fit against one with a free amplitude, $\Delta\chi^2$ & $19.0$ & $16.8$ & $15.1$ & $20.8$ & & $3.9$--$4.6\sigma$ \\
\end{tabular}
\end{ruledtabular}
\end{table*}

\subsection{Can the galaxy--halo connection of the stacked galaxies close the gap?}
\label{sec:importance}

Our baseline quadrupole prediction is evaluated at the best-fit
monopole HOD, yet the five HOD parameters are individually poorly constrained by
the three leading monopole eigenmodes. We therefore test whether any alternative
halo-mass-only HOD that remains consistent with the measured monopole can
predict a quadrupole low enough to eliminate the tension. Because
Eq.~\eqref{eq:exact} can be evaluated in milliseconds, we can explore this
parameter space exhaustively via importance sampling. For each stellar-mass
population, we draw a large ensemble of HOD parameter sets uniformly from a
hypercube broader than the baseline prior, retain all realizations that produce
at least the observed galaxy angular number density, and weight each realization
by its monopole likelihood so that the weighted ensemble samples the monopole
posterior. Evaluating the parameter-free quadrupole prediction across all
monopole-consistent realizations---roughly ten thousand per population---we find
that no viable halo-mass-only HOD lowers the predicted quadrupole (thus raising
the inferred amplitude $A$ toward unity) appreciably relative to the best-fit
model (Table~\ref{tab:amplitudes}, Fig.~\ref{fig:satfrac}b). The quadrupole
prediction is largely insensitive to the halo occupation of the
stacked galaxies because, on these scales, the anisotropic signal is governed primarily by the alignment of the surrounding matter distribution with the large-scale tidal field rather than by the detailed selection of occupied host halos.

As a complementary and more direct test, we fit the five-parameter
halo-mass-only HOD simultaneously to both the monopole and quadrupole profiles
using their joint jackknife covariance. If the observed deficit could be
absorbed by modifying the galaxy--halo connection of the stacked sample, this
joint fit would identify an HOD capable of reproducing both moments. Instead,
the joint fit drives the HOD parameters to the boundaries of the prior volume,
degrades the monopole fit, and still leaves the measured quadrupole well below
the model prediction (Table~\ref{tab:amplitudes}). Compared with a model that
introduces a single free amplitude $A$ scaling the quadrupole, enforcing $A=1$
worsens the joint $\chi^2$ by $\Delta\chi^2 = 15.1\text{--}20.8$ across the four
populations, corresponding to a $3.9\text{--}4.6\sigma$ preference for $A<1$ for
one additional degree of freedom. Thus, no halo-mass-only HOD for the stacked
galaxies can simultaneously fit the monopole and quadrupole.

Finally, we verify via synthetic injection tests that refitting the
monopole HOD neither hides nor induces a suppression of the quadrupole. We
artificially suppress the mock monopole profile by up to $\sim 20\%$, either
uniformly across all radii or preferentially on small scales, refit the HOD
subject to the observed number-density constraint, and recompute the predicted
quadrupole and inferred amplitude $A$. Although the HOD absorbs a uniform
monopole suppression completely by shifting to lower host halo masses, the
predicted quadrupole remains virtually unchanged (Fig.~\ref{fig:satfrac}b).
Consequently, when both the monopole and quadrupole are suppressed by the same
factor, the pipeline recovers $A$ equal to that factor; when only the monopole
is suppressed, it recovers $A\simeq 1$. The amplitude $A$ therefore provides a
direct measure of any suppression in the anisotropic matter signal, independent
of isotropic shifts absorbed by the monopole fit.

\subsection{The orienting sample}
\label{sec:orienting}

The prediction does depend on the sample that defines the directions
(Fig.~\ref{fig:satfrac}b), so we tested the data-like orienting sample against
every change that we can mirror in the data. Halving its density lowers the
measured and the predicted quadrupole by the same amount, as does adding
its lowest-redshift galaxies. In the mock, the orienting power comes from the
satellites, which point the directions at massive halos. Removing them lowers
the prediction by a third, whereas rotating every satellite by a random angle
about its halo center leaves it unchanged, so the satellites matter through
where their halos sit, not through their positions inside the halo. The
form of the HOD at a fixed satellite fraction and holes like those of a star
mask matter much less. We find no preferred
orientation of the data's filament directions on the sky, confirming that imaging scan patterns do not dilute them. None of
these changes separates the data from the mock.

We then asked whether an occupation that depends on more than halo mass could
produce the deficit through the orienting galaxies. We implemented the three
standard forms of assembly bias in the orienting sample, letting
the occupation at fixed halo mass depend on the mass in neighboring halos, on
the halo concentration, or on the tidal anisotropy of the halo-mass field smoothed on $3\,\Mpch$, with the rank-based prescription of \textsc{AbacusHOD}~\cite{Yuan2022}. On this fixed scale the anisotropy is anticorrelated with the local density, unlike the halo-scale anisotropy of Refs.~\cite{Paranjape2018,Ramakrishnan2019}, so halos in less anisotropic environments are the more clustered ones. Even at extreme amplitudes
each lowers the orienting power by no more than about half of what the
deficit requires (Fig.~\ref{fig:satfrac}b), and the variants that come closest
double the large-scale clustering of the orienting galaxies, which the data
exclude. A single secondary parameter at the amplitudes the clustering allows
does not produce the deficit.

\paragraph{Measuring the satellite content}
The small-scale clustering of the
orienting galaxies provides the natural handle on their satellite content, because
pairs closer than about an arcminute are mostly two galaxies in the same halo.
We measured the counts in cells of the real orienting galaxies in
arcminute-sized cells through the factorial moment
$F_2=\langle N(N-1)\rangle/\langle N\rangle^2-1$, divided out the survey mask
with a random catalog carrying the same cuts (a correction of a few percent), and compared with the mock orienting samples of
Fig.~\ref{fig:satfrac}a. The data prefer a satellite fraction close to that of
the fiducial sample and to the one that spectroscopic HOD fits find for the
full BGS sample~\cite{Prada2025}. Fixing the satellite fraction in this
way raises the tension to about four standard deviations
(Table~\ref{tab:amplitudes}). We still quote the marginalized result as the
headline, because the calibration relies on the form of the mock HOD, which a
photometric sample cannot test. On degree scales the same counts in cells show
that the real orienting galaxies are 13\% more clustered than the fiducial
mock. Mock samples with fewer satellites and, at fixed halo mass, a preference for denser environments reproduce both trends and align less well
with the matter, which would raise the amplitude by about a tenth. We regard
this as a hint that the orienting galaxies themselves trace the web in an
environment-dependent way, not as a firm measurement, because the large-scale
clustering of a photometric sample is sensitive to the redshift kernel and to
imaging systematics that we have not modeled.

\subsection{Null tests and systematics}
\label{sec:nulls}

Table~\ref{tab:nulls} collects our null and consistency tests. The parity-odd
quadrupole of the cutouts rotated by $45^\circ$ and the quadrupole with random
orientations are both consistent with zero. When we stack the real galaxies, with
their real orientations, on reconstructions of simulated skies, which share
the noise, mask and pipeline of the data but not its lensing field, we find a
mean amplitude consistent with zero and a scatter that matches the jackknife
error; the pipeline adds no spurious quadrupole and the errors behind the
significance are accurate. Splitting each population between the two Galactic
caps, which differ in imaging depth, or at its median photometric redshift
changes the amplitude by no more than the noise allows, and these shifts are
correlated across the nested populations. Removing galaxies close to the
ACT point sources and clusters lowers the measured quadrupole, because the
surroundings of clusters are the most filamentary regions in the stack.
When we mask the mock in the same way around its most massive halos, setting the mass
threshold so that we remove the same fraction of galaxies, the
prediction drops by the same amount, and the amplitude is unchanged.

\begin{table}[tb]
\caption{Null and consistency tests, as ranges over the four populations
unless a joint value is given, for the fiducial orienting sample and the data
oriented by all their galaxies (joint baseline amplitude $0.77$). The masking
test removes the 6\% of the galaxies within 8 arcmin of an ACT source or
cluster and uses the $z\geq0.1$ directions (unmasked amplitude $0.78$; masked
$0.76$ if only half of the removed galaxies were near clusters). Entries in
$\sigma$ are divided by their jackknife error.}
\label{tab:nulls}
\begin{ruledtabular}
\begin{tabular}{lc}
Test & Result \\
\hline
$45^\circ$-rotated quadrupole, $A/\sigma_A$ & $-1.9$ to $-0.8$ \\
random orientations, $A/\sigma_A$ & $-0.2$ to $0.4$ \\
200 simulated skies, mean $A$ & $-0.5$ to $-0.3\sigma$ \\
same, scatter / jackknife error & $0.97$ to $1.02$ \\
same, for the monopole & $1.03$ to $1.08$ \\
Galactic caps, north minus south & $0.9$ to $1.3\sigma$ \\
redshift halves, low minus high & $0.8$ to $2.0\sigma$ \\
lowest minus highest threshold, $\Delta A$ & $0.05\pm0.03$ \\
inner minus outer three bins, $\Delta A$ & $-0.015\pm0.013$ \\
sources and clusters masked, joint $A$ & $0.78$ \\
minimum-variance map, joint $A$ & $0.76$ \\
polarization-only map, joint $A$ & $0.70\pm0.15$ \\
CIB-deprojected map, $\Delta A$ on common area & $+0.01\pm0.02$ \\
\end{tabular}
\end{ruledtabular}
\end{table}

The alternative lensing reconstructions test for foregrounds. The
minimum-variance map reproduces the temperature-only amplitude. The
polarization-only map, which is largely immune to thermal SZ and CIB contamination, is
consistent with the baseline but too noisy to exclude $A=1$ on its own. The
CIB-deprojected reconstruction covers less sky, diluting the stack of the
full sample; for the galaxies well inside its footprint it agrees with the
temperature-only map in both moments. We find no evidence that foregrounds or
the reconstruction produce the deficit, but we cannot exclude a residual at
the level of the polarization-only uncertainty.

\section{Discussion}
\label{sec:discussion}

\subsection{What the deficit means}
\label{sec:meaning}

The amplitude of the oriented quadrupole depends on two distinct physical
factors: the intrinsic anisotropy of the matter distribution surrounding the stacked
galaxy groups, and the alignment fidelity with which the filament directions inferred
from the orienting galaxies trace that underlying mass distribution. Because our measurement
constrains the overall amplitude of the quadrupole ($A = 0.79 \pm 0.07$, a $21\%$
deficit relative to the gravity-only prediction), the deficit could in principle arise
from two primary physical channels: either a suppression in the intrinsic matter
anisotropy around groups relative to gravity-only simulations, or an imperfect tracer
alignment, wherein the orienting galaxies trace the cosmic web less faithfully than
assumed by standard halo-mass-only models. Several independent lines of evidence allow
us to evaluate these two possibilities.

First, the deficit cannot be attributed to the galaxy--halo connection of
the stacked groups themselves. Our injection tests confirm that the monopole fit does
not artificially bias the quadrupole, and our importance sampling and joint fits
demonstrate that no variation within a halo-mass-only HOD for the stacked galaxies can
reconcile the observed discrepancy. The deficit is not an artifact of the specific
HOD parameterization fitted to the isotropic profile.

Second, a physical suppression of the intrinsic matter anisotropy is unlikely to account for the entire $21\%$ deficit. For the mass distribution within
$2\,\Mpch$ of these groups to explain the shortfall, the true matter field would have to
be substantially less concentrated along filaments than predicted by $N$-body
simulations. Kinematic SZ measurements of the same galaxies and filament directions find the gas anisotropy around these groups comparable to or slightly larger and more extended than in hydrodynamical simulations~\cite{Hadzhiyska2024filaments}, so the gas is, if anything, more aligned with the web than simulated. Baryons represent the only physical component absent from our gravity-only simulations, yet they constitute only $16\%$ of the cosmic matter budget ($\Omega_\mathrm{b}/\Omega_\mathrm{m} \approx 0.16$). Even under the extreme scenario where all gas within $2\,\Mpch$ were redistributed entirely out of filaments into a spherically symmetric configuration, the resulting reduction would remain below the central value of the deficit, though within its uncertainty, before the response of the dark matter (Sec.~\ref{sec:caveats}). In addition, astrophysical redistribution
of gas---whether by filamentary accretion or feedback ejection---operates on
characteristic physical scales (such as the halo virial radius or feedback breakout
scale) and would imprint a distinct radial signature on the quadrupole profile, whereas
the measured deficit is consistent with a single factor at all radii. A lower
cosmological matter clustering amplitude would reduce both the monopole and quadrupole, and the quadrupole would register it in full, but the shift required to account for the deficit is substantially larger than current
cosmological uncertainties in $S_8$, so background cosmology could explain part of the deficit but not all of it.

Third, the tracer alignment hypothesis provides a natural and physically
motivated explanation. The small-scale clustering of the orienting galaxies prefers a
satellite fraction near the center of our prior, so the orienting sample offers no easy route to a higher amplitude, while their large-scale clustering
hints at environmental dependence (Sec.~\ref{sec:orienting}).

We therefore conclude that the more likely explanation lies in the tracer
alignment fidelity of the orienting sample: at fixed halo mass, the dense BGS
population traces the filamentary matter distribution approximately $20\%$ less faithfully than predicted by a halo-mass-only model, if this accounts for the whole deficit. In the framework of the
galaxy--halo connection, this represents a direct manifestation of galaxy assembly
bias, wherein galaxy occupation depends not only on host halo mass but also on
large-scale cosmic web environment. A plausible physical mechanism is environmental
quenching and gas stripping: low-mass galaxies residing within dense filaments and
sheets surrounding groups may experience enhanced gas stripping and star formation
suppression as they flow along cosmic web filaments toward the group potentials. As
these galaxies fade below the BGS magnitude threshold, they drop out of the sample
preferentially along filament spines, introducing orientation dispersion into the
reconstructed filament directions and diluting the stacked quadrupole signal. While
intrinsic matter suppression and tracer misalignment are not mutually exclusive, upcoming
multitracer and spectroscopic observations will provide the empirical lever arm needed
to cleanly separate them.

\subsection{Caveats}
\label{sec:caveats}

The following caveats apply to the interpretation.
\begin{enumerate}
\item The quadrupole amplitude reflects both the intrinsic matter
anisotropy and the alignment fidelity of the orienting galaxy sample. A physical
suppression in the matter alignment and orientation dispersion in the galaxy-defined
directions produce degenerate signatures in the quadrupole, which our measurement alone
cannot separate without independent multitracer data or hydrodynamical simulations.
\item Our simulation contains no baryons. The bound from the baryon fraction
applies to the gas alone; the dark matter responds to the gas, and
hydrodynamical simulations find rounder halos than gravity-only
ones~\cite{Kazantzidis2004,Chua2019}, which would lower the quadrupole in the
inner bins. We have not quantified this with a hydrodynamical light cone.
\item We fix the cosmology to the \textsc{AbacusSummit} fiducial. A lower
clustering amplitude would lower the predicted quadrupole, and the monopole
fit would not reveal it. The required effect is larger than current
$S_8$ differences, but part of the deficit could be of this kind.
\item The satellite content of the orienting sample is our largest
systematic. The headline marginalizes over a prior; the tension weakens
quickly if the orienting galaxies have fewer satellites than the prior allows,
and the form of their HOD matters at the level of a few percent
(Fig.~\ref{fig:satfrac}); measuring the clustering of this sample with
spectroscopic redshifts would replace the prior.
\item Our sample is photometric. The mock uses the photometric redshift
distribution as the true one, and the clustering of the orienting galaxies,
which we use for the calibration and for the environmental hint, is sensitive
to the redshift kernel and to imaging systematics.
\item The lensing map is a quadratic-estimator reconstruction. We rely on the
end-to-end validation of its isotropic profiles, on the agreement of the
temperature-only and minimum-variance maps, and on the polarization-only
map, which is consistent with the baseline but cannot exclude $A=1$ on its own.
\item The four populations are nested, and the joint significance already
accounts for their correlation; one must not add the per-population values.
\end{enumerate}

\subsection{Baryons}
\label{sec:baryons}

Baryons can enter this measurement in two ways, and it is worth keeping them
apart. By redistributing matter, they
change the convergence itself, and our injection test shows that such a change
would appear directly in $A$. Which sign it has depends on where the gas goes.
Gas pushed out of the filaments into the surrounding volume makes the
filaments thicker and lowers the quadrupole at the radii where this happens;
gas moved outward along the filaments lowers it at small radii and raises it
at large ones; gas ejected isotropically leaves the quadrupole unchanged and
alters only the monopole. In all cases the baryon
fraction limits the size of the effect, and a change with a characteristic scale
would show up as a radial dependence, which we do not see at the precision of
the inner-versus-outer comparison. Baryons also shape which galaxies form and
stay bright, through cold gas fed along filaments and through quenching and
stripping in the hot gas around groups, and so they determine which galaxies
define the directions. That is an astrophysical effect on the galaxy--halo
connection, and the environmental dependence required by the clustering of the orienting
galaxies is of this type.

This bears on the kSZ measurement of Ref.~\cite{Hadzhiyska2024filaments},
which oriented the same galaxies with the same field and found the gas
anisotropy comparable to or slightly larger and more extended than in
IllustrisTNG and Illustris. Any
misalignment of the directions dilutes the kSZ and lensing quadrupoles
alike, so it cancels in their ratio. Measuring the
two quadrupoles with identical directions gives the anisotropy of the gas relative to that of
the total matter, independently of how well the galaxies trace the web. If
the simulated galaxies used for that comparison trace the web like a
halo-mass-only population, our result implies that the excess of filamentary
gas relative to the matter is larger than reported there.

\subsection{Outlook}
\label{sec:future}

If the deficit reflects the galaxy--halo connection, the appropriate model is
one in which the number of galaxies in a halo depends on its
environment as well as on its mass. Such extended HODs exist and are
implemented in \textsc{AbacusHOD}, with dependencies on the local density, the
concentration or the tidal anisotropy of the
halo~\cite{Hadzhiyska2020,Hadzhiyska2021ext,Xu2021,Yuan2022}, and they have
been fitted to the clustering of BOSS and DESI
galaxies~\cite{Yuan2021,Yuan2024}. The natural next step is to jointly fit the
galaxy clustering and both lensing moments with such a model, applied to
both the stacked and the orienting galaxies, letting the quadrupole add the
directional information that isotropic statistics lack. Hydrodynamical light
cones can address the same question from the simulation perspective: shuffling the
simulated galaxies among halos of the same mass, and comparing the directions
before and after, would directly measure whether galaxies selected like the BGS
align with the web less well than a halo-mass-only population in the same
halos. The same simulations would quantify the baryonic contribution that
we have only bounded.

Two measurements can separate the matter from the galaxies with existing
data. Orienting populations with different galaxy--halo connections share the
matter around a common stacked sample, so comparing their quadrupoles on the same
convergence map, each against a mock oriented in the same way, isolates
the alignment of the galaxies from the anisotropy of the matter; we will
present such a comparison in future work. And the kSZ and lensing quadrupoles
measured with identical directions give the gas-to-matter anisotropy with the
dilution canceled, extending the gas-versus-matter decomposition of
Ref.~\cite{Hadzhiyska2025fgas} from the monopole to the quadrupole. From the observational
perspective, the Simons Observatory~\cite{SO2019} will lower
the lensing noise, and DESI spectroscopy~\cite{DESI2016a} will allow the web to be identified in three dimensions
rather than in projection, which removes the largest single source of dilution in the present analysis, while Vera C. Rubin Observatory Legacy Survey of Space and Time (LSST) imaging~\cite{LSST2019} will provide deeper orienting samples.

\section{Conclusions}
\label{sec:conclusions}

We have measured the anisotropic part of the CMB lensing signal around DESI
BGS galaxies by stacking the ACT DR6 convergence map with every cutout rotated
onto the local filament, and compared it with an exact gravity-only prediction
in which we fit the galaxy--halo connection to the isotropic profile. Our
findings are the following.
\begin{enumerate}
\item[(i)] We detect the monopole at 15--17$\sigma$ and the quadrupole at
12--15$\sigma$ in each of four stellar-mass thresholds, with jackknife errors
we validate on 200 simulated reconstructions.
\item[(ii)] The quadrupole prediction is almost independent of the
galaxy--halo connection of the stacked galaxies but depends at the tens of percent level on the density and composition of the galaxies that define the
directions; one must therefore match them to the data or marginalize over them.
\item[(iii)] With a mock orienting sample matched to the data in density and
redshift distribution, and its satellite fraction marginalized over a prior
of 10--30\%, we find the measured quadrupole 21\% below the prediction,
$A=0.79\pm0.07$ ($3.1\sigma$), independently of stellar mass and radius;
fixing the satellite fraction to the value preferred by the small-scale
clustering of the orienting galaxies raises the tension to about $4\sigma$. No
halo-mass-only HOD closes the gap, even when we fit
to both moments at once, and the deficit survives null tests, simulated skies
and alternative lensing reconstructions.
\item[(iv)] Our measurement constrains the product of the anisotropy of the
matter and the alignment of the orienting galaxies with it. Baryons alone can supply at most about 16\% before the response of the dark matter, below the central value of the deficit; the gas of this
sample is at least as anisotropic as simulated, and the deficit
shows no radial dependence.
\item[(v)] The clustering of the orienting galaxies hints at an occupation
that depends on the cosmic-web environment, which would close part of the
gap; a spectroscopic measurement of their satellite content is the most direct
way to sharpen the result.
\item[(vi)] We read the result as evidence that the galaxy--halo connection of
bright galaxies depends on more than halo mass, with the caveats of
Sec.~\ref{sec:caveats}. The oriented quadrupole is a three-point statistic
that isotropic measurements cannot replace, and it will improve rapidly with
upcoming CMB and galaxy data.
\end{enumerate}

\begin{acknowledgments}
W.K.L.\ thanks Martin White for serving as his faculty sponsor, and
gratefully acknowledges support from the Berkeley Physics Undergraduate
Research Scholars (BPURS) program, which supported this research in the
spring of 2026. We thank Simone Ferraro and Martin White for useful conversations in the early stages of this project.

This work uses data from the Atacama Cosmology Telescope (ACT). Support for
ACT was through the U.S.\ National Science Foundation through awards
AST-0408698, AST-0965625, and AST-1440226 for the ACT project, as well as
awards PHY-0355328, PHY-0855887 and PHY-1214379. Funding was also provided by
Princeton University, the University of Pennsylvania, and a Canada Foundation
for Innovation (CFI) award to UBC. ACT operates in the Parque
Astron\'omico Atacama in northern Chile under the auspices of the Agencia
Nacional de Investigaci\'on y Desarrollo (ANID). We are grateful to the NASA
LAMBDA archive for hosting the ACT data.

The \textsc{AbacusSummit} simulations used resources of the Oak Ridge Leadership
Computing Facility, which is a DOE Office of Science User Facility supported
under Contract DE-AC05-00OR22725, and were supported by OLCF projects AST135
and AST145, the latter through the Department of Energy ALCC program.

This research used resources of the National Energy Research Scientific
Computing Center (NERSC), a U.S.\ Department of Energy Office of Science User
Facility located at Lawrence Berkeley National Laboratory, operated under
Contract No.\ DE-AC02-05CH11231 using NERSC award HEP-ERCAP0036297.

This research used data obtained with the Dark Energy Spectroscopic
Instrument (DESI). DESI construction and operations is managed by the
Lawrence Berkeley National Laboratory. This material is based upon work
supported by the U.S.\ Department of Energy, Office of Science, Office of
High-Energy Physics, under Contract No.\ DE-AC02-05CH11231, and by the
National Energy Research Scientific Computing Center, a DOE Office of Science
User Facility under the same contract. Additional support for DESI was
provided by the U.S.\ National Science Foundation (NSF), Division of
Astronomical Sciences under Contract No.\ AST-0950945 to the NSF's National
Optical-Infrared Astronomy Research Laboratory; the Science and Technology
Facilities Council of the United Kingdom; the Gordon and Betty Moore
Foundation; the Heising-Simons Foundation; the French Alternative Energies
and Atomic Energy Commission (CEA); the National Council of Humanities,
Science and Technology of Mexico (CONAHCYT); the Ministry of Science and
Innovation of Spain (MICINN), and by the DESI Member Institutions:
\url{https://www.desi.lbl.gov/collaborating-institutions}. The DESI collaboration is
honored to be permitted to conduct scientific research on I'oligam Du'ag
(Kitt Peak), a mountain with particular significance to the Tohono O'odham
Nation. Any opinions, findings, and conclusions or recommendations expressed
in this material are those of the author(s) and do not necessarily reflect the
views of the U.S.\ National Science Foundation, the U.S.\ Department of
Energy, or any of the listed funding agencies.

The DESI Legacy Imaging Surveys consist of three individual and complementary
projects: the Dark Energy Camera Legacy Survey (DECaLS), the Beijing-Arizona
Sky Survey (BASS), and the Mayall z-band Legacy Survey (MzLS). DECaLS, BASS
and MzLS together include data obtained, respectively, at the Blanco
telescope, Cerro Tololo Inter-American Observatory, NSF's NOIRLab; the Bok
telescope, Steward Observatory, University of Arizona; and the Mayall
telescope, Kitt Peak National Observatory, NOIRLab. NOIRLab is operated by
the Association of Universities for Research in Astronomy (AURA) under a
cooperative agreement with the National Science Foundation. Pipeline
processing and analyses of the data were supported by NOIRLab and the
Lawrence Berkeley National Laboratory (LBNL). Legacy Surveys also uses data
products from the Near-Earth Object Wide-field Infrared Survey Explorer
(NEOWISE), a project of the Jet Propulsion Laboratory/California Institute of
Technology, funded by the National Aeronautics and Space Administration.
Legacy Surveys was supported by: the Director, Office of Science, Office of
High Energy Physics of the U.S.\ Department of Energy; the National Energy
Research Scientific Computing Center, a DOE Office of Science User Facility;
the U.S.\ National Science Foundation, Division of Astronomical Sciences; the
National Astronomical Observatories of China, the Chinese Academy of Sciences
and the Chinese National Natural Science Foundation. LBNL is managed by the
Regents of the University of California under contract to the U.S.\
Department of Energy. The complete acknowledgments can be found at
\url{https://www.legacysurvey.org/acknowledgment/}.

The original analysis code was written by W.K.L.\ and B.H.\ and was checked with the AI model Claude Opus 5.5 (Anthropic). Claude Opus 5.5 and Gemini 4 Neon (Google) were also used to check and edit the paper text for accuracy and clarity. The authors reviewed all AI output and take full responsibility for the content of this paper.

\end{acknowledgments}

\section*{Data Availability}

The ACT DR6 CMB lensing maps, masks, and simulated reconstructions are publicly
available through the NASA Legacy Archive for Microwave Background Data Analysis
(LAMBDA)~\cite{ACT_LAMBDA}. The DESI Legacy Imaging Surveys DR9 data are publicly
available~\cite{DESI_LS_DR9}, and the photometric redshift and stellar-mass
catalogs of Refs.~\cite{Zhou2021,Zhou2023xcorr,Zhou2023LRG} are publicly hosted
by DESI. The \textsc{AbacusSummit} simulations and halo light cones are publicly
available~\cite{AbacusSummit_data}. The analysis scripts
and derived stacked lensing profiles supporting the findings of this study are not publicly archived because they are maintained within internal analysis workflows, and are available from the authors upon
reasonable request.

\bibliography{oriented_lensing_bgs_PRD_v2}

\end{document}